\documentclass[pra,twocolumn,showpacs,superscriptaddress,floatfix]{revtex4-2}
\usepackage{graphicx}
\usepackage{epstopdf} 
\usepackage{amsmath}
\usepackage{epsfig}
\usepackage{latexsym}
\usepackage{amsfonts}
\usepackage{graphics}
\usepackage{bm}
\usepackage{braket}
\usepackage{dsfont}
\usepackage{soul}
\usepackage{ulem}
\usepackage{bbm}
\usepackage{hyperref}
\usepackage{nicefrac, xfrac}
\usepackage{bbold}

\usepackage{mathtools}

\usepackage{helvet}

\graphicspath{ {./Graphics/} }
\begin{document}

\date{\today}
\author{J. Mumford}
\affiliation{Department of Physics and Astronomy, University of Victoria, Victoria, British Columbia V8P 5C2, Canada}
\affiliation{Homer L. Dodge Department of Physics and Astronomy, The University of Oklahoma, Norman, Oklahoma 73019, USA}
\affiliation{Center for Quantum Research and Technology, The University of Oklahoma, Norman, Oklahoma 73019, USA}
\author{R. J. Lewis-Swan}
\affiliation{Homer L. Dodge Department of Physics and Astronomy, The University of Oklahoma, Norman, Oklahoma 73019, USA}
\affiliation{Center for Quantum Research and Technology, The University of Oklahoma, Norman, Oklahoma 73019, USA}

\begin{abstract}
We investigate whether the spectral properties of an unknown perturbing operator acting on a time-evolved quantum state can be identified through metrological quantities, including fidelity out-of-time-ordered correlators, multiple quantum coherences (MQCs), and quantum Fisher information. We show that, for fully chaotic dynamics, the long-time averages of these quantities reproduce random-state averages, eliminating their dependence on both the initial state and the Hamiltonian governing the evolution. These averages are instead governed by the density of states (DOS) of the perturbing operator, allowing its spectral properties to be characterized. In fully connected spin models, the MQCs in particular clearly distinguish between rotation and twisting perturbations and exhibit kinks signaling ground-state and excited-state quantum phase transitions. In contrast, for systems with local spin interactions, such as one-dimensional spin chains, the similar DOS of different perturbing operators makes them difficult to distinguish through these quantities.
\end{abstract}

\title{Quantum Chaos as a Probe of Operator Spectra}
\date{today}

\maketitle

\section{Introduction}
A fundamental way to obtain information about a quantum system is to compare its state before and after a change through the quantum fidelity \cite{zanardi06}. Because states belonging to distinct phases may become rapidly distinguishable as a control parameter is varied, ground-state fidelity can act as a probe to characterize quantum phase transitions: minima in the overlap identify regions in which the ground-state wavefunction changes most rapidly \cite{gu10}. The same idea can be extended beyond the ground state.  The ground state fidelity is replaced by excited state fidelities where they and their corresponding fidelity susceptibilities \cite{you07,gu10,albuquerque10} help to reveal abrupt changes of the excited-state wavefunctions at critical energies \cite{chen07,tian20,swan21,rivera22}. Fidelity is also a natural performance measure in quantum-information protocols. In quantum annealing, the overlap of the dynamically evolved state with the instantaneous or final target ground state quantifies unwanted excitations which undermine the success of the annealing process \cite{hauke20}. In gate-based quantum circuits, average gate fidelities are used to estimate gate errors, quantifying how closely an implemented circuit reproduces its ideal action \cite{magesan11,magesan12}.

In many situations, the quantity of interest is not the fidelity between the initial and final quantum states, but the underlying process that gives rise to the change between them.  For instance, if some process characterized by some \textit{unknown} parameter $\phi$ takes an initial quantum state to a final one, $\hat{\rho} \to \hat{\rho}_\phi$, then the quantum Fisher information (QFI) \cite {braunstein94,braunstein96} can be used to quantify how well $\phi$ can be estimated based on measurements of $\hat{\rho}_\phi$ through the quantum Cram\'{e}r-Rao bound \cite{pezze18}.  When $\phi$ is a perturbation, the QFI can be extracted from a dynamical version of the fidelity called the fidelity out-of-time-ordered correlations (FOTOCs) \cite{swan19,swan20,kirkova22} which requires both forward and backward time propagation \cite{macri16}.  Despite this requirement, the precise control of many-body quantum systems has made it possible to explore these correlations through many-body echoes \cite{garttner17,li17,meier19}.

Here, we consider a complementary inverse problem. Rather than using fidelity only to determine whether two states differ, or using the QFI to estimate the strength of a perturbation generated by a known operator, we ask whether these quantities (among others) can be used to identify any properties of the operator responsible for an observed state change when it is initially unknown. Related inverse problems have been explored through quantum Hamiltonian learning, where experimental measurements and Bayesian inference are used to identify unknown parameters within an assumed Hamiltonian model \cite{wang17}. In contrast, our approach seeks to characterize an unknown generator through the response of quantum states to its perturbation.  Specifically, given an initial state, $\hat{\rho}$, and a nearby perturbed state $\rho_\phi^{\hat{A}} = e^{i\phi\hat A}\hat{\rho} e^{-i\phi\hat A}$, we seek signatures that distinguish the unknown generator, $\hat{A}$. We investigate this problem for random states and characterize the resulting quantities through ensemble averages. Random-state averaging removes features tied to a chosen initial state leaving the dependence on both the perturbation $\phi$ and the generator $\hat{A}$. Random states arise in the context of fully chaotic quantum dynamics, making our results a useful limiting case for understanding the more complex behavior of partially chaotic systems \cite{reimann08}. 

We study the long-time averages (LTAs) of FOTOCs and the QFI under fully chaotic dynamics, together with the closely related multiple-quantum coherences (MQCs) \cite{garttner17,garttner18}. Originally developed in the context of NMR \cite{baum85,sanchez09,alvarez15}, MQCs resolve the density matrix into coherence sectors and quantify their respective strengths. We find that, up to small fluctuations, the LTAs of these quantities are determined solely by the perturbation strength $\phi$ and the density of states (DOS) of the generator $\hat{A}$. Because the DOS is a global spectral property determined by the full set of eigenvalues of $\hat{A}$, these quantities can distinguish generators only through global features of their spectra. We demonstrate this behavior in fully connected spin systems by considering three distinct generators: one-axis rotations (OARs), one-axis twisting (OAT), and a critical generator that undergoes a quantum phase transition (QPT). Among the quantities considered, the LTA of the MQCs provides the clearest distinction between these cases, developing a divergence or multiple kinks in the cases of OAT and critical $\hat{A}$, respectively. We further investigate generators in 1D spin chains, which are composed of more local interactions between spins, and find that they become difficult to distinguish through these quantities, as their DOS often approach similar Gaussian-like forms. These results show that some of the information about an unknown generator can survive chaotic dynamics, but also highlight the limitations of our approach.

\section{Preliminaries}

Throughout this work, we focus on ensemble averages over random quantum states, which can arise naturally from fully chaotic dynamics. A standard route to generating such dynamics is through periodically driven, or kicked, systems described by a Hamiltonian of the form

\begin{equation}
\hat{H}_{\mathrm{C}}(t) = \hat{H}_{\mathrm{free}} + \hat{H}_{\mathrm{kick}} \sum_k\delta(t-k\tau)
\label{eq:kickham}
\end{equation}
where $\tau$ denotes the kicking period.  Setting $\tau = 1$, the stroboscopic evolution over one period is generated by the Floquet operator 

\begin{equation}
\hat{U}_{F} = e^{-i \hat{H}_{\mathrm{kick}}} e^{-i \hat{H}_{\mathrm{free}}}.
\end{equation}
After $k$ kicks, an initial state $\hat{\rho}(0)$ evolves to $\hat{\rho}(k) =  \hat{U}_{F}^k  \hat{\rho}(0) (\hat{U}_{F}^k)^{\dagger}$.  We emphasize that Hamiltonians of the form of Eq.\ \eqref{eq:kickham} do not ensure chaotic dynamics and the emergence of chaos depends on the specific choices of $\hat{H}_{\mathrm{free}}$ and $\hat{H}_{\mathrm{kick}}$.


We examine the LTA of various quantities related to the comparison between a state before and after it has been perturbed.  We begin by analyzing the long-time dynamics of \textit{pure} states, and then show how these results are modified in the case of mixed states near the end of this section.  To simplify expressions, we introduce the notation $\overline{O} = \lim_{K \to \infty} \tfrac{1}{K+1}\sum_{k=0}^K O(k)$ to denote the LTA of a time-dependent function $O(k)$.  In practice, this limit is approximated by choosing $K$ to be much larger than any characteristic timescale of the system.  After $k$ kicks, the state is perturbed, $\hat{\rho}^{\hat{A}}_\phi(k) = \hat{U}_\phi^{\hat{A}} \hat{\rho}(k)(\hat{U}_\phi^{\hat{A}})^{\dagger}$, where the perturbation is generated by the unitary operator $\hat{U}_\phi^{\hat{A}} = e^{-i \phi \hat{A}}$ with Hermitian operator $\hat{A}$ and strength $\phi$.  Our central question is whether the LTA of the resulting chaotic dynamics retains information about the generator $\hat{A}$.

\subsection{Fidelity Out-of-Time-Ordered Correlation Function\label{sec:FOTOC}}

We begin by explicitly introducing the three quantities of interest in this work, starting with the FOTOC which quantifies the similarity between two states,

\begin{equation}
F_\phi^{\hat{A}}(k) = \mathrm{tr} \left [\hat{\rho}^{\hat{A}}_\phi(k) \hat{\rho}(k)\right].
\label{eq:FOTOC}
\end{equation}
Here we take the two states being compared to be the perturbed and unperturbed time evolved states.  When there is no perturbation the FOTOC reduces to the time evolved purity $\gamma(k) = \mathrm{tr} \left [ \hat{\rho}(k)^2\right ]$, which is unity for pure states.  For an initial pure state $\vert \psi(0)\rangle$, the FOTOC can be expressed as

\begin{equation}
    F_\phi^{\hat{A}}(k) =\left \vert \langle \psi (0) \vert  (\hat{U}_F^k)^\dagger \hat{U}_\phi^{\hat{A}} \hat{U}_F^k\vert \psi(0)\rangle \right\vert^2.
\end{equation}
This expression shows that the FOTOC can be measured experimentally when backward time evolution is accessible. Starting from the initial state, the system is evolved forward, subjected to the perturbation, and then evolved backward. The backward evolution requires reversal of the signs of the free and kick Hamiltonians (as well as switching their order of operation), $\hat{H}_{\mathrm{free}} \to -\hat{H}_{\mathrm{free}}$ and $\hat{H}_{\mathrm{kick}} \to -\hat{H}_{\mathrm{kick}}$.  The reversal of a Hamiltonian’s sign has been both proposed and experimentally demonstrated in a variety of AMO quantum simulators \cite{linnemann16,garttner17,swingle16,li17}.  The FOTOC is then obtained by measuring the probability of returning to the initial state.

For a pure initial state, expanding the perturbing unitary operator in the eigenbasis of $\hat{A}$, $e^{-i \phi\hat{A}} = \sum_j e^{-i \phi a_j} \vert a_j \rangle \langle a_j\vert$, the FOTOC becomes

\begin{equation}
F_\phi^{\hat{A}}(k) =  \sum_{i,j} p_i(k) p_j(k)e^{ i \phi \left( a_i - a_j\right )}
\label{eq:LTAFOTOC1}
\end{equation}
where $p_i(k) =  \langle a_i \vert \hat{\rho}(k) \vert a_i \rangle$ is the probability for the time dependent state to be in the $i^\mathrm{th}$ eigenstate of $\hat{A}$.  Here, we assume that the fully chaotic dynamics ensure that the dynamics is also ergodic and although the state fluctuates in time, a long-time average smooths those fluctuations, so that it approximately covers the Hilbert space equally.  This means that for the Hilbert space dimension, $\mathcal{D}$, the LTA of the product of the probabilities can be approximated as $\overline{p_i p_j } \approx 1/\mathcal{D}^2$.  This approximation fails when $i=j$, however, the number of such terms in the sum scales linearly with $\mathcal{D}$ whereas the number of off-diagonal terms scales quadratically.  Therefore, when $\mathcal{D}\gg1$ and $\phi$ is small enough such that many off-diagonal terms contribute significantly to the sum in Eq.\ \eqref{eq:LTAFOTOC1}, the approximation holds.  
Under this assumption, the LTA of the FOTOC becomes

\begin{equation}
\overline{F_{\phi,\mathrm{C}}^{\hat{A}}} \approx \left \vert \frac{1}{\mathcal{D}} \sum_{i} e^{ i \phi a_i}\right \vert^2 =\left \vert \int dx\lambda_x^{\hat{A}}e^{i\phi x}\right \vert^2
\label{eq:LTAFOTOC2}
\end{equation}
where in the second equation the FOTOC is in terms of the normalized density of states (DOS) of $\hat{A}$, $\lambda_x^{\hat{A}} = \frac{1}{\mathcal{D}} \sum_i \delta (x - a_i)$.  Equation \eqref{eq:LTAFOTOC2} establishes a key connection between the FOTOC and the spectral properties of the perturbing operator, which will play a central role in the derivations that follow.

%

\subsection{Multiple Quantum Coherences}

The second quantity of interest is the set of the MQC amplitudes which are related to the FOTOC via Fourier transform,

\begin{equation}
I_m^{\hat{A}}(k) = \sum_\phi  F_\phi^{\hat{A}}(k) e^{i\phi m}.
\label{eq:MQCs}
\end{equation}
Substituting Eq.\ \eqref{eq:LTAFOTOC1} into Eq.\ \eqref{eq:MQCs}, under fully chaotic dynamics, the LTA of the MQCs are approximately

\begin{eqnarray}
\overline{I_{m,\mathrm{C}}^{\hat{A}}} &\approx&  \frac{1}{\mathcal{D}^2} \sum_{i,j} \delta (m - a_j + a_i) \label{eq:MQCchaos} \\
&\approx& (\lambda^{\hat{A}} \star\lambda^{\hat{A}})(m)
\label{eq:convol}
\end{eqnarray}
where $(\lambda^{\hat{A}} \star\lambda^{\hat{A}})(m) = \int_{-\infty}^{\infty}\lambda^{\hat{A}}_x \lambda^{\hat{A}}_{x+m} dx $ is the auto-correlation function of the DOS.  Equation \eqref{eq:MQCchaos} shows that, after chaotic dynamics have removed the dependence on the particular state, the MQC amplitude at coherence order $m$ is determined by the number of pairs of eigenvalues of $\hat{A}$ separated by $m$. Compared with the FOTOC, the MQCs resolve finer spectral information about $\hat{A}$ through their more direct dependence on eigenvalue differences.

\subsection{Quantum Fisher Information}

The last quantity of interest is the QFI.  A lower bound on the QFI is provided by twice the second moment of the MQCs

\begin{equation}
    \mathcal{F}^{\hat{A}}(k) \geq 2 \sum_m m^2 I_m^{\hat{A}}(k)
    \label{eq:QFI}
\end{equation}
where the bound is saturated for pure states. Assuming a pure state and fully chaotic evolution, taking the LTA of \eqref{eq:QFI} and substituting Eq.\ \eqref{eq:MQCchaos} into it gives

\begin{eqnarray}
\overline{\mathcal{F}^{\hat{A}}_{\mathrm{C}}} &\approx& 2 \frac{1}{\mathcal{D}^2}\sum_{i,j} (a_j-a_i)^2 \\
&=& 4\left [ \frac{\mathrm{tr} (\hat{A}^2)}{\mathcal{D}} -\frac{ \mathrm{tr} (\hat{A} )^2}{\mathcal{D}^2}\right ].
\label{eq:QFItr}
\end{eqnarray}

Of the three quantities considered, the QFI provides the least detailed information about $\hat{A}$, as it depends only on spectral averages and therefore cannot resolve finer structure within the spectrum. Nevertheless, we calculate its LTA for completeness and because the QFI can itself be used to distinguish between integrable and chaotic spin dynamics \cite{shi25}.  Equation~\eqref{eq:QFItr} may equivalently be written as $\overline{\mathcal{F}^{\hat{A}}_{\mathrm{C}}} \approx 4\left [ \mathrm{tr} (\hat{\rho}_\infty\hat{A}^2) -\mathrm{tr} (\hat{\rho}_\infty\hat{A} )^2\right ]$ where $\hat{\rho}_\infty = \mathbb{1}/\mathcal{D}$ is the infinite temperature density matrix.  The equal weighting of all states reflects their uniform accessibility under fully chaotic dynamics and is a result of the assumption of ergodicity made in Sec.\ \ref{sec:FOTOC}.


\subsection{Mixed States}

For mixed initial states, the previous results for the FOTOC and the MQCs are modified by a factor of the initial state purity $\gamma_0 = \gamma(0) = \mathrm{tr}\left [\hat{\rho}(0)^2\right ]$ resulting in the following relations

\begin{equation}
\tfrac{\overline{F_{\phi,\mathrm{C}}^{\hat{A}}}^\prime}{\overline{F_{\phi,\mathrm{C}}^{\hat{A}}}}=\tfrac{\overline{I_{m,\mathrm{C}}^{\hat{A}}}^\prime}{\overline{I_{m,\mathrm{C}}^{\hat{A}}}}  \approx \gamma_0
\label{eq:puremixed}
\end{equation}
where the mixed versions of the quantities are denoted by the prime.  The relations in Eq.\ \eqref{eq:puremixed} are derived in Appendix \ref{sec:LTAmixed}.  For the remainder of the paper, pure initial states will be used unless specified otherwise.

\subsection{Mean Level Spacing Ratio}

As an independent measure of chaos, we use the mean level-spacing ratio defined as

\begin{equation}
    r \equiv \frac{1}{\mathcal{D}}\sum_m{r_m}, \hspace{15pt} r_m = \frac{\mathrm{min}\left (d_{m+1},d_m \right )}{\mathrm{max} \left ( d_{m+1},d_m \right )}
\end{equation}
where $d_m=\theta_{m+1}-\theta_m$ is the difference between adjacent eigenphases.  The eigenphases themselves can be calculated by finding the eigenvalues of $\hat{U}_F$ which are of the form $u_m=e^{i\theta_m}$, so $\theta_m=-i\ln u_m$. It is expected that in the normal phase $r$ will be close to the Poissonian prediction of $r_P=2\ln2-1\approx 0.386$ while in the chaotic phase it will be close to the value of the circular orthogonal ensemble (COE) $r_{\mathrm{COE}}=4-2\sqrt{3}\approx 0.536$ \cite{atas13}.  Therefore, to determine when chaos fully emerges, we will calculate the scaled mean level-spacing ratio

\begin{equation}
    \tilde{r} = \left \vert \frac{r - r_{\mathrm{P}}}{r_{\mathrm{COE}} - r_{\mathrm{P}}}\right \vert
\end{equation}
which will be near zero in the normal phase and near unity in the fully chaotic phase.

\section{Results}\label{sec:results}

Ideally, one would like to reconstruct the DOS of $\hat{A}$ directly from the FOTOC or MQCs. In general, however, this is not possible, as both quantities depend only on the squared magnitude of the characteristic function of the DOS as shown in Eq.\ \eqref{eq:LTAFOTOC2}. As a result, certain spectral information is lost. For example, translations and reflections of the DOS, $\lambda_{x+c}^{\hat{A}}$ and $\lambda_{-x}^{\hat{A}}$, respectively, leave the FOTOC and MQC distributions unchanged. What is preserved, however, is the distribution of pairwise eigenvalue differences. In the remainder of this work, we therefore focus on properties of $\hat{A}$ that are encoded in these spectral differences, rather than attempting to reconstruct its full DOS. This information is particularly transparent in the MQCs, where the coherence order $m$ directly resolves contributions from pairs of eigenvalues separated by $m$, as shown in Eq.\ \eqref{eq:MQCchaos}.

In many cases, $\hat{A}$ is quite simple, corresponding to the generator of a translation \cite{swan19} or a rotation \cite{garttner17,garttner18}, so exact or approximate expressions for the chaotic LTAs of the FOTOC, MQCs, and QFI can be derived.  In the following subsections, we consider such cases in spin systems with both fully connected (all-to-all) interactions and more local interactions in spin chains.

\subsection{Fully Connected Spins}

\begin{figure}[t]
\centering
\includegraphics[scale=0.125]{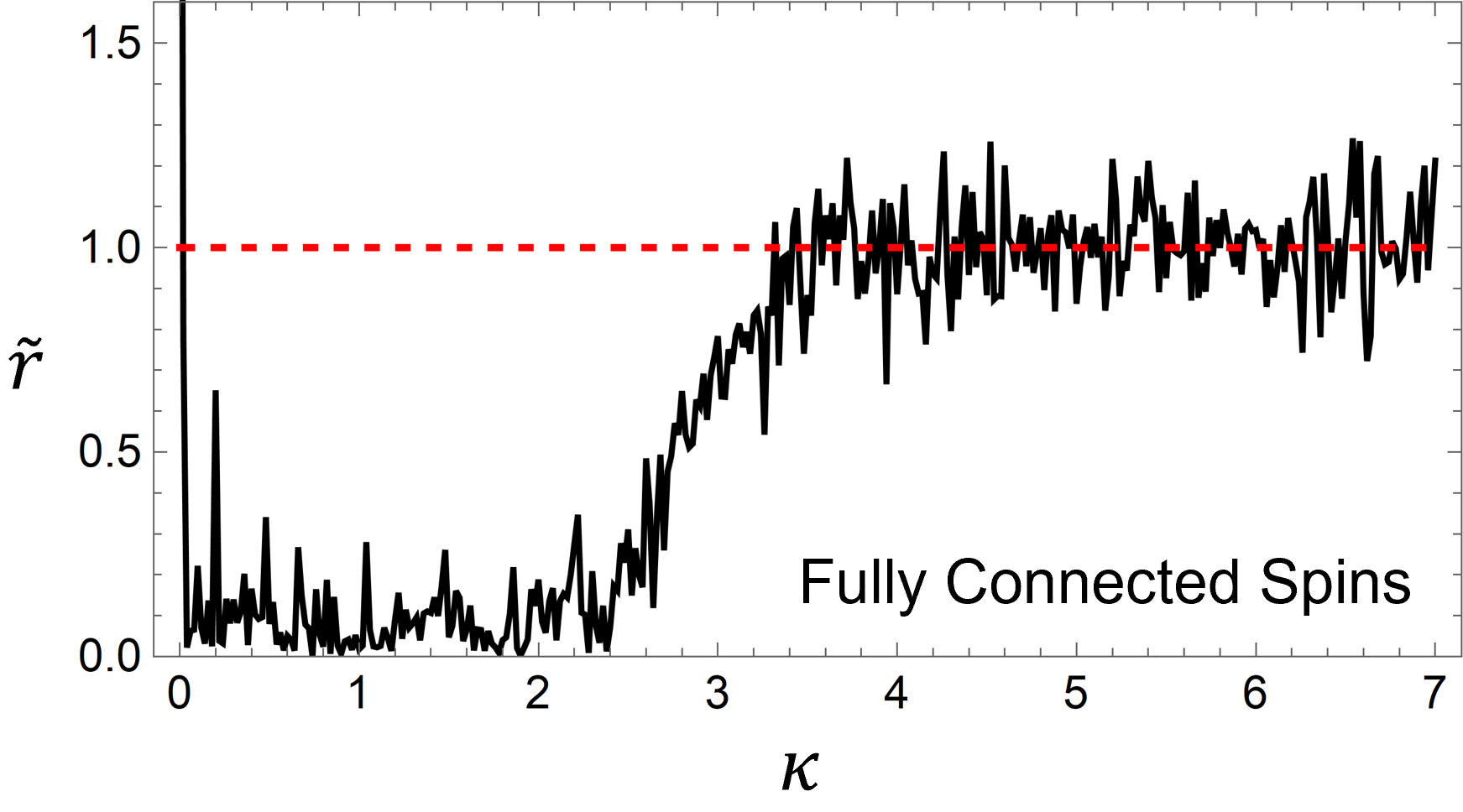}
\caption{Scaled mean level-spacing ratio, $\tilde{r}$,  as a function of the all-to-all interaction strength, $\kappa$.  The spacings are calculated from the eigenphases of the Floquet operator in Eq.\ \eqref{eq:floqFC} with $N = 400$ and $\delta = 0.1$.}
\label{fig:rscaledGS}
\end{figure}

Collections of $N$ identical two-state particles can take the form of a giant spin-$N/2$ particle with spin operators $\hat{S}_\alpha = \sum_{i=1}^N \hat{\sigma}_i^\alpha/2$, where $\hat{\sigma}_i^\alpha$ is the Pauli matrix representing the two states of the $i^\mathrm{th}$ particle  and $\alpha=x, y, z$.  Specific details of the Hamiltonian generating the dynamics or the initial state of the spins are not important because, for a large number of spins, any Hamiltonian which generates fully chaotic dynamics is equivalent and will turn any initial state into a random orthonormal vector.  For our purposes, we choose a version of the kicked top to generate the dynamics whose free and kicked Hamiltonians are

\begin{eqnarray}
    \hat{H}_{\mathrm{free}} &=& \frac{\pi}{2} \hat{S}_x  \\
    \hat{H}_{\mathrm{kick}} &=& \frac{\kappa}{N}\hat{S}_z^2 + \delta \hat{S}_z.
    \label{eq:freekickFC}
\end{eqnarray}
This results in the Floquet operator

\begin{equation}
\hat{U}_F = e^{-i\left ( \tfrac{\kappa}{N} \hat{S}_z^2+ \delta \hat{S}_z\right )}e^{-i \tfrac{\pi}{2} \hat{S}_x}
\label{eq:floqFC}
\end{equation}
where $\kappa$ sets the strength of the all-to-all interactions, while the term proportional to $\delta$ explicitly breaks the parity symmetry $\hat{S}_z \to -\hat{S}_z$, thereby preventing the spectrum of $\hat{U}_F$ from splitting into separate even- and odd-parity symmetry sectors.  For $\delta \ll1$, the transition to chaos occurs at $\kappa \approx 4.4$ \cite{haake87}.  Figure \ref{fig:rscaledGS} shows the scaled mean level-spacing ratio $\tilde{r}$ as a function of $\kappa$ for $\delta = 0.1$ which confirms the transition to chaos at $\kappa \approx 4.4$.  In the following subsections, we set $\kappa = 5.0$ and $\delta =0.1$, so that the dynamics is well within the chaotic phase.

\begin{figure}[t]
\centering
\includegraphics[width=\columnwidth]{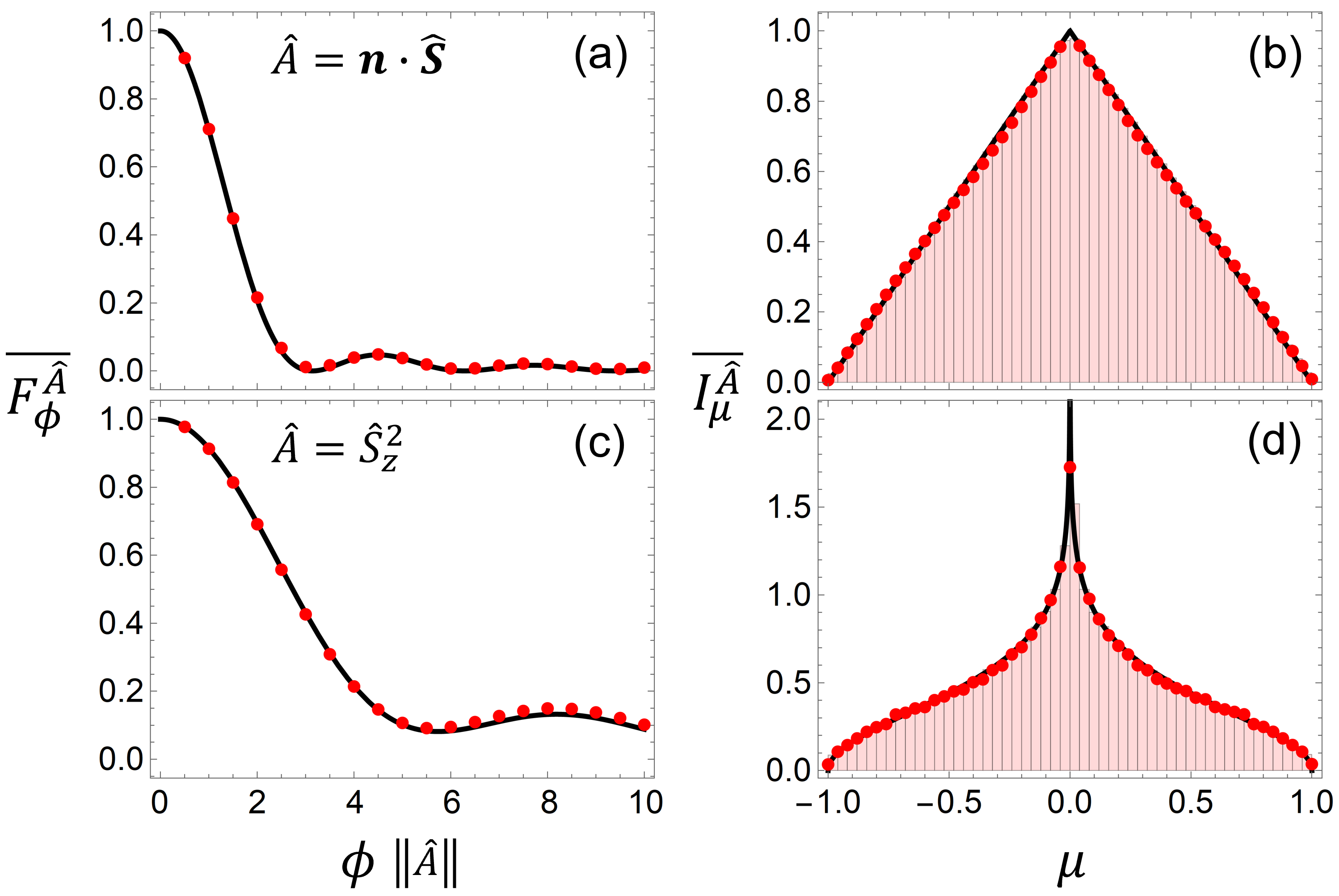}
\caption{FOTOCs and MQCs for fully connected spin systems. In all panels, red dots represent numerical data and black curves denote the corresponding analytic expressions. Panels (a) and (b) show the LTAs of the FOTOC as a function of scaled perturbation strength $\phi \|\hat{A}\|$ and the MQCs as a function of the scaled coherence order $\mu$ for the generator $\hat{A} = \bm{n}\cdot\bm{\hat{S}}$, with the analytic results given by Eqns.\ \eqref{eq:nS} and \eqref{eq:PDFOAR}, respectively. Panels (c) and (d) present the corresponding results for $\hat{A} = \hat{S}_z^2$, with analytic expressions from Eqns.\ \eqref{eq:FOTOCOAT} and \eqref{eq:PDFOAT}. The red histograms in panels (b) and (d) are calculated numerically from Eq.\ \eqref{eq:MQCchaos}. Results are shown for $N=200$ and the average is taken over 2000 kicks.}
\label{fig:FOTOCpic}
\end{figure}

\subsubsection{One-Axis Rotation}

The simplest form of a perturbation for giant spin systems is OARs generated by  $\hat{A} = \bm{n}\cdot\bm{\hat{S}}$ where $\bm{n} = (n_x,n_y,n_z)$ is a unit vector specifying the direction of the axis of rotation and $\bm{\hat{S}} = (\hat{S}_x, \hat{S}_y, \hat{S}_z)$.  For even $N$, the spectrum of $\hat{A}$, $\{p\}$, takes integer values in the range $-N/2\leq p\leq N/2$, so $a_{p} = p$ in Eq.\ \eqref{eq:LTAFOTOC2} and the Hilbert space dimension is $\mathcal{D} = N+1$.  One can use the relation $\sum_{p = -N/2}^{N/2} e^{i p \phi} = \sin\left [ (N+1)\tfrac{\phi}{2}\right ]/\sin\left(\tfrac{\phi}{2}\right) $ and the approximation $\mathcal{D} \approx N$ for $N \gg1$ to get

\begin{equation}
\overline{F_{\phi,\mathrm{C}}^{\bm{n}\cdot\bm{\hat{S}}}} \approx \left [\frac{ \sin \left (\tfrac{1}{2} N \phi\right)}{N\sin\left (\tfrac{1}{2} \phi \right)}\right ]^2.
\label{eq:nS}
\end{equation}
Figure \ref{fig:FOTOCpic}(a) shows a comparison between Eq.\ \eqref{eq:nS} (black curve) and the exact result from the LTA of Eq.\ \eqref{eq:FOTOC} (filled red circles) for $\hat{A} = \bm{n}\cdot\bm{\hat{S}}$.  Both agree well and capture the nodes at $\phi \| \hat{A}\| = \phi N/2 = k\pi$, where $k = 1,2,3, \ldots$ which stem from the eigenvalues of $\bm{n}\cdot\bm{\hat{S}}$ being equally spaced.  The components of $\bm{n}$ are chosen randomly and we expect the same qualitative plot for any direction.  In the thermodynamic limit, the FOTOC becomes increasingly sharply peaked around $\phi=0$, reflecting the increasing sensitivity of random states to the perturbation.

The MQCs can be calculated from Eq.\ \eqref{eq:MQCchaos} giving

\begin{eqnarray}
    \overline{I_{m,\mathrm{C}}^{\bm{n}\cdot\bm{\hat{S}}}} &\approx& \frac{1}{N^2}\sum_{p_1,p_2=-N/2}^{N/2} \delta (m - p_1+p_2)  \nonumber \\
    &=&  \frac{1}{N}\left ( 1- \frac{\vert m \vert}{N}\right ) \nonumber \\
     \overline{I_{\mu,\mathrm{C}}^{\bm{n}\cdot\bm{\hat{S}}}} &\approx&  \left ( 1- \vert \mu \vert\right ), \label{eq:PDFOAR}
\end{eqnarray}
 where in the last equation we have written the MQC amplitudes as a probability density function (PDF) with $\mu = m/m_{\mathrm{max}}^{\bm{n}\cdot\bm{\hat{S}}}$ and $m_{\mathrm{max}}^{\bm{n}\cdot\bm{\hat{S}}} = N$.  Figure \ref{fig:FOTOCpic}(b) compares the analytic expression in Eq.\ \eqref{eq:PDFOAR} (black lines) with the exact results from the LTA of Eq.\ \eqref{eq:MQCs} (red dots) and the histogram from Eq.\ \eqref{eq:MQCchaos}, again showing excellent agreement. The simple form of the MQC distribution reflects the absence of nontrivial structure in the spectrum of $\hat{A}=\bm{n}\cdot\hat{\bm{S}}$. In the limit $N\gg1$, the scaled eigenvalues $z=2p/N$ may be regarded as possible values of a uniform random variable $Z\sim U(-1,1)$, with constant normalized DOS $\lambda_z^{Z}=1/2$ in the range $-1\leq z\leq1$. The MQCs are therefore determined by the distribution of the difference of two independent uniform random variables, yielding the triangular distribution in Eq.\ \eqref{eq:PDFOAR}.  This example also highlights a loss of information about uniform spectral degeneracies in the LTAs of both the FOTOC and the MQCs. If every eigenvalue of $\hat{A}$ were, for example, exactly twofold degenerate, the normalized DOS would remain unchanged. 

Since $\mathrm{tr}(\bm{n}\cdot \hat{\bm{S}}) = 0$, the LTA of the QFI is simply 

\begin{equation}
\overline{\mathcal{F}_{\mathrm{C}}^{\bm{n}\cdot\bm{\hat{S}}}} \approx 4\frac{\mathrm{tr}[(\bm{n}\cdot\bm{\hat{S}})^2]}{(N+1)} = \frac{N}{3} (N+2).
\end{equation}
This result exhibits Heisenberg scaling and has previously been used to indicate multi-particle entanglement \cite{hyllus12,shi25}.

\subsubsection{One-Axis Twisting}
One-axis twisting (OAT) is generated by the nonlinear spin operator $\hat{A}=\hat{S}_z^2$. The spectrum of $\hat{S}_z^2$ is twofold degenerate, apart from the nondegenerate eigenvalue at zero since the eigenvalues are simply $p^2$ where, from the previous section, $p$ takes integers values in the range $-N/2 \leq p \leq N/2$ (when $N$ is even). This is an example of uniform degeneracy, so the LTAs will not detect this aspect of the spectrum. However, the spectrum does exhibit nontrivial structure, with the eigenvalues more closely spaced at lower values and becoming progressively farther apart toward the upper end of the spectrum.  

Although expressions for the LTAs of the FOTOC and the MQCs cannot be derived exactly like in the previous case, for $N\gg1$, the mean field approximation can be made by replacing the discrete eigenvalues with the continuous variable $p^2 \to N^2z^2/4$, where $z$ has a range of $-1\leq z \leq 1$.  Therefore, the LTA of the FOTOC in Eq.\ \eqref{eq:LTAFOTOC2} can be represented as the integral $\overline{F_\phi^{\hat{S}_z^2}} \approx \left \vert \tfrac{1}{2} \int_{-1}^1dz e^{i \tfrac{N^2}{4} \phi z^2 } \right \vert^2$ resulting in the expression

\begin{equation}
    \overline{F_{\phi,\mathrm{C}}^{\hat{S}_z^2}} \approx \frac{\pi}{N^2\phi}\left \vert \mathrm{erf}\left ( \tfrac{1}{2}N\sqrt{i\phi}\right ) \right \vert^2, \hspace{20pt} \phi \geq 0
    \label{eq:FOTOCOAT}
\end{equation}
where $\mathrm{erf}(x) =\tfrac{2}{\sqrt{\pi}} \int_0^x e^{-t^2}dt$ is the error function.  Figure \ref{fig:FOTOCpic}(c) compares the analytic expression in Eq.\ \eqref{eq:FOTOCOAT} (black curve) with the exact numerical results for the LTA of the OAT operator (red dots). The main qualitative feature distinguishing this FOTOC from that of the OAR operator in panel (a) is the absence of nodes. For a nonuniform DOS, exact nodes are generally less prevalent because contributions from different regions of the spectrum contribute with unequal weights to the Fourier transform of the DOS, preventing the complete destructive interference required for it to vanish. In the case of OAT, there are no nodes for finite $\phi$. 

To calculate the LTA of the MQCs, we use the DOS of $\hat{S}_z^2$ together with Eq.\ \eqref{eq:convol}. In the large-$N$ limit, the DOS can be approximated by the probability distribution of the random variable $Y=Z^2$, where, as before, $Z\sim U(-1,1)$. This gives $\lambda_y^{Y}=1/(2\sqrt{y})$, with support on $0<y<1$. The LTA of the MQCs is then obtained from the autocorrelation of $\lambda_y^{Y}$, resulting in the approximate PDF

\begin{equation}
    \overline{I_{\mu,\mathrm{C}}^{\hat{S}_z^2}} \approx \,  \tfrac{1}{2}\mathrm{arcsech}\left (\sqrt{\vert\mu\vert}  \right),
    \label{eq:PDFOAT}
\end{equation}
where $\mu=m/m_{\mathrm{max}}^{\hat{S}z^2}$ and  $m_{\mathrm{max}}^{\hat{S}_z^2}=N^2/4$. The analytic expression is compared with the exact numerical results in Fig.\ \ref{fig:FOTOCpic}(d). In contrast to the relatively modest difference between the FOTOCs in panels (a) and (c), the corresponding MQC distributions in panels (b) and (d) are much more distinct. In particular, the OAT distribution exhibits a pronounced peak at $\mu=0$, arising from the clustering of eigenvalues of $\hat{S}_z^2$ near the lower end of its spectrum. This clustering produces an enhanced number of pairs of eigenvalues with small spectral separations.

More generally, such a peak is expected whenever the spectrum exhibits a global clustering of eigenvalues and therefore provides a clear signature of a nonuniform DOS of $\hat{A}$. The peak becomes increasingly pronounced as the spectral clustering is enhanced. This can be illustrated by considering the more general operator $\hat{A}=\hat{S}_z^\alpha$, where $\alpha$ is a positive even integer. Its normalized DOS in the large-$N$ limit is $\lambda_y^{\hat{S}z^\alpha}=y^{1/\alpha-1}/\alpha$. As $\alpha$ increases, the DOS becomes progressively concentrated near $y=0$, approaching a delta function in the limit $\alpha\rightarrow\infty$. In this limit, the distribution of spectral differences is concentrated at $\mu=0$, such that $\overline{I_{\mu,\mathrm{C}}^{\hat{S}_z^\alpha}}\rightarrow\delta(\mu)$. Thus, the MQCs provide a particularly direct means of identifying global clustering within the spectrum of the perturbing operator.

For completeness, we calculate the LTA of the QFI, which is

\begin{eqnarray}
    \overline{\mathcal{F}_{\mathrm{C}}^{\hat{S}_z^2}} &\approx& 4\left [\frac{\mathrm{tr}(\hat{S}_z^4)}{(N+1)}- \frac{\mathrm{tr}(\hat{S}_z^2)^2}{(N+1)^2}\right ] \nonumber \\
    &=& \frac{N}{45}(N-1)(N+2)(N+3).
    \label{eq:OATQFI}
\end{eqnarray}



%



\subsubsection{Critical Fully Connected Models}

\begin{figure}[t]
\centering
\includegraphics[scale=0.105]{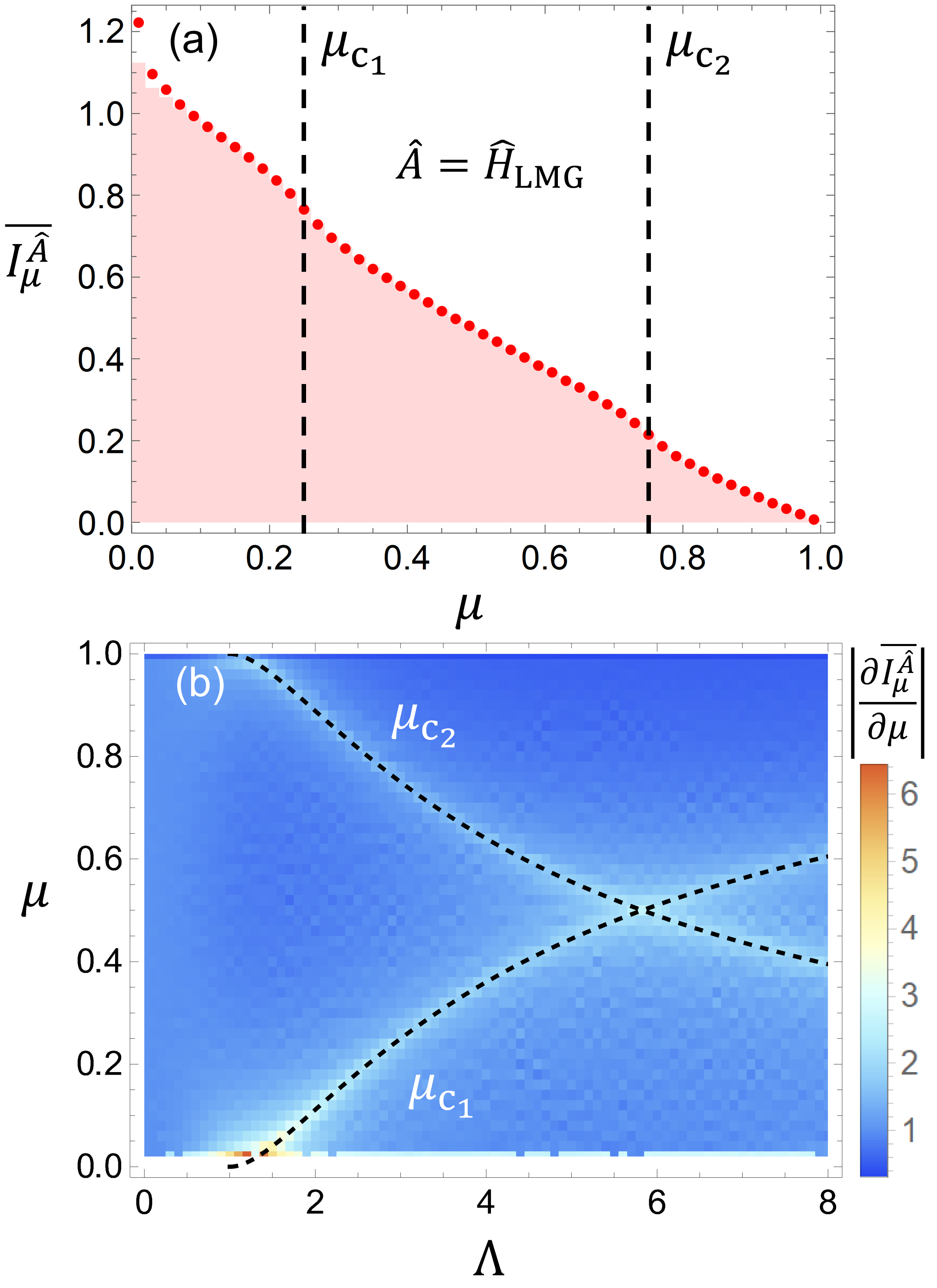}
\caption{LTA of the MQCs for $\hat{A} = \hat{H}_{\mathrm{LMG}}$. (a) Positive half of the MQC spectrum for $\Lambda=3$ as a function of the scaled coherence order $\mu$. The vertical dashed lines indicate the critical values $\mu_{c_1}$ and $\mu_{c_2}$, at which the number of singularities contributing to the integral in Eq.\ \eqref{eq:convolH} decreases from two to one and from one to zero, respectively. (b) Density plot of $\left \vert \partial \overline{I_\mu^{\hat{A}}}/\partial\mu\right \vert$ as a function of $\mu$ and $\Lambda$. The dashed curves indicate the corresponding critical values $\mu_{c_1}$ and $\mu_{c_2}$. Results are shown for $N=800$, with the LTA evaluated over 200 kicks.}
\label{fig:MQCDense}
\end{figure}

Thus far, we have considered relatively simple perturbation operators, such as generators of rotations and twists. However, we can also consider more complex operators with nontrivial spectral structure. Here, we will use the chaotic  LTA of the MQCs to probe the spectral properties of Hamiltonians which can exhibit quantum phase transitions (QPTs).

A Hamiltonian exhibiting a QPT, denoted by $\hat{H}_{\mathrm{QPT}}$, can display a divergence in the DOS at a critical energy $E_c$. Such a divergence represents a nonuniform clustering of the energy levels that directly modifies the DOS and $\textit{can}$ therefore be detected. In fully connected models, this divergence is often logarithmic, with $\lambda_E^{\hat{H}{\mathrm{QPT}}}\sim-\ln|E-E_c|$ as $E\to E_c$. We now show that the MQCs can reveal not only the presence of this spectral singularity, but also its distance from the spectral edge. To demonstrate this, we begin with the autocorrelation function form of the LTA of the MQCs,

\begin{equation}
    \overline{I_{\mu,\mathrm{C}}^{\hat{H}_{\mathrm{QPT}}}} = \int_{0}^{1-\mu}\lambda^{\hat{H}_{\mathrm{QPT}}}_\varepsilon\lambda^{\hat{H}_{\mathrm{QPT}}}_{\varepsilon+\mu}d\varepsilon, \hspace{10pt} \mu \geq0.
    \label{eq:convolH}
\end{equation}
The variable $\varepsilon =(E-E_{\min})/(E_{\max} - E_{\min})$ is the scaled energy which has a range of $0\leq \varepsilon\leq 1$.  In this expression, whether the divergence in the DOS contributes to the integral or not depends on the value of $\mu$. Specifically, it may enter through both factors of the DOS, only one factor, or neither. For positive $\mu$, increasing $\mu$ generally leads to two distinct transitions. The first occurs at $\mu_{c_1} = \min\left(1 - \varepsilon_c, \varepsilon_c \right),
$ where the divergence contribution changes from coming from both factors to only one.  A second transition occurs at $\mu_{c_2} = \max\left(1 - \varepsilon_c, \varepsilon_c \right)$, beyond which the divergence no longer contributes to the integral.  Therefore, we expect sudden changes in the MQCs at these points.  

To explore this idea, we take the Hamiltonian $\hat{H}_\mathrm{QPT}$ to be the Lipkin–Meshkov–Glick (LMG) model \cite{lipkin65,meshkov65,glick65}, which combines the OAT and the OAR generators into a twist-and-turn Hamiltonian \cite{muessel15,pezze18,sorelli19},

\begin{equation}
\hat{H}_\mathrm{LMG} = -\frac{2\Lambda}{N}\hat{S}_z^2 - 2\hat{S}_x,
\label{eq:LMGham}
\end{equation}
At a critical value of $\Lambda$, $\Lambda_c = 1$, the system undergoes a ground-state QPT: for $\Lambda < 1$, the ground state is nondegenerate, while for $\Lambda > 1$, it becomes doubly degenerate. In the thermodynamic limit, $N \to \infty$, this transition is accompanied by a divergence in the DOS at the ground state energy. As $\Lambda$ is increased further, this singularity becomes logarithmic and moves upward in the spectrum marking the energy of the excited-state QPT.  For large $N$, the minimum, maximum, and critical energies are approximately $E_{\min} \approx -N(\tfrac{\Lambda}{2}+\tfrac{1}{2\Lambda})$, $E_{\max} \approx N$ and $E_c \approx -N$.  Using the scaled energy variable previously introduced, the scaled critical energy is $\varepsilon_c = \left (\tfrac{\Lambda-1}{\Lambda+1}\right)^2$.  Substituting $\varepsilon_c$ into the expressions for the transition values of $\mu$ gives $\mu_{c_1} = \min\left[\tfrac{4\Lambda}{(\Lambda+1)^2},\left (\tfrac{\Lambda-1}{\Lambda+1}\right)^2\right]$ and $\mu_{c_2} = \max\left[\tfrac{4\Lambda}{(\Lambda+1)^2},\left (\tfrac{\Lambda-1}{\Lambda+1}\right)^2\right]$.  

Figure \ref{fig:MQCDense}(a) shows the positive half of the MQCs for $\hat{A} = \hat{H}_\mathrm{LMG}$ with $\Lambda =3$.  The critical values $\mu_{c_1}=1/4$ and $\mu_{c_2}=3/4$, indicated by the vertical dashed lines, coincide with the locations at which the MQCs exhibit nonanalytic behavior in the form of kinks.  To further highlight the nonanalyticity, Fig.~\ref{fig:MQCDense}(b) displays the quantity $\left|\partial \overline{I^{\hat{A}}_\mu}/\partial\mu\right|$ as a density plot in the $\Lambda\mu$-plane.  The numerical data are obtained using the finite difference approximation $ \tfrac{\partial\overline{I^{\hat{A}}_\mu}}{\partial\mu} \approx \tfrac{\overline{I^{\hat{A}}_{\mu+\Delta\mu}}-\overline{I^{\hat{A}}_{\mu}}}{\Delta\mu}$, with a step size of $\Delta \mu = 0.02$.  Prominent peaks are observed along the dashed curves $\mu_{c_1}$ and $\mu_{c_2}$, confirming that the MQCs are sensitive to variations in $\mu$ at these critical values.  There are two notable points in the density plot: the first is at $(\Lambda,\mu)=(1,0)$, where $\left|\partial \overline{I^{\hat{A}}_\mu}/\partial\mu\right|$ reaches its global maximum. At this point, the two singularities contributing to Eq.~\eqref{eq:convolH} overlap, producing the strongest nonanalytic response of the MQCs. The second point is at $(\Lambda,\mu)=(3+2\sqrt{2},1/2)$, where the singularity is in the middle of the spectrum resulting in  $\mu_{c_1}=\mu_{c_2}=1/2$. Here, both singularities disappear as $\mu$ increases through $1/2$. However, unlike the previous case, the singularities do not overlap as they vanish, resulting in a noticeably weaker response of the MQCs to changes in $\mu$.  

The arguments underlying the appearance of peaks in the derivative of the MQCs are quite general and therefore extend to a broader range of perturbations. For example, adding the term $-\chi\hat{S}_y^2$ to the LMG Hamiltonian in Eq.\ \eqref{eq:LMGham} can produce a DOS with two logarithmic divergences \cite{ribeiro08}. In this case, one generally expects more kinks in the MQC spectrum. The LMG model also captures the behavior of simpler perturbations, such as the two-axis countertwisting operator, $\hat{A} \sim\hat{S}_x^2 - \hat{S}_y^2$, whose DOS exhibits a logarithmic divergence at the center of the spectrum \cite{kitagawa93,arias23}. This corresponds to the case $\mu_{c_1}=\mu_{c_2}=1/2$ of the LMG model.

These results suggest that chaotic dynamics could be used to prepare states for probing the spectral properties of more complex perturbation operators. In quantum simulators with collective spin interactions, such as trapped-ion or cavity-QED systems, measurements of the resulting MQCs could reveal singularities associated with excited-state quantum phase transitions and their locations within the energy spectrum.

\subsection{Spin Chains}

In contrast to fully connected models, different spin chain operators often exhibit similar Gaussian-like DOS \cite{santos12,keating15,segovia25}. This arises because spin chain operators are composed of many local or quasi-local operators, $\hat{A} = \sum_i \hat{h}_i$. In many cases, the eigenvalues of each $\hat{h}_i$ can be regarded as those of a discrete random variable, and their sum leads, via a central limit argument, to an approximately normal distribution for the DOS, $\lambda_x^{\hat{A}} \approx \mathcal{N}(x;\mu_A, \sigma_A^2)$.  Since the operators $\hat{h}_i$ are often traceless, this means that $\mu_A = \mathrm{tr}(\hat{\rho}_{\infty}\hat{A}) = 0$.  Therefore, approximate expressions for LTAs of the FOTOC, MQCs, and QFI depend only on the infinite temperature variance of $\hat{A}$,

\begin{equation}
    \sigma_A^2 =\mathrm{tr}(\hat{\rho}_{\infty}\hat{A}^2)= \tfrac{1}{\mathcal{D}} \mathrm{tr}(\hat{A}^2),
    \label{eq:AvarSC}
\end{equation}
%
%
%
where for a 1D chain of spin-1/2 particles $\mathcal{D} = 2^N$.  Taking the DOS as a normal distribution with zero mean, approximate expressions for the LTAs can be calculated explicitly for many different spin chain operators,

\begin{eqnarray}
    \overline{F_{\phi,\mathrm{C}}^{\hat{A}}} &\approx& e^{-\sigma_A^2 \phi^2} \label{eq:FOTOCSC}\\
    \overline{I_{m,\mathrm{C}}^{\hat{A}}} &\approx& \frac{1}{\sqrt{4\pi \sigma_A^2}} e^{-\tfrac{m^2}{4 \sigma_A^2}} \label{eq:MQCSC}\\
    \overline{\mathcal{F}_{\mathrm{C}}^{\hat{A}}} &\approx& 4 \sigma_A^2. \label{eq:QFISC} 
\end{eqnarray}
The Gaussian form of the MQC distribution in Eq.\ \eqref{eq:MQCSC} was previously identified in the dynamics of solid state NMR experiments \cite{baum85}. For $\hat{A}=\hat{I}^z=\sum_i^N\hat{I}_i^z$, where $\hat{I}_i^z$ is the $z$-component of the spin-$1/2$ operator for the $i^{\mathrm{th}}$ nuclear spin, the distribution was suggested to be Gaussian with $\sigma_A^2=N(t)/4$, where $N(t)$ denotes the number of nuclear spins that have become correlated at time $t$. The Gaussian form arises from calculating the number of different configurations the correlated spins can have. In our case, the assumption of ergodicity implies that the dynamics explore the entire spin space, so all $N$ spins are correlated resulting in a variance of $N/4$, agreeing with Eq.\ \eqref{eq:AvarSC} where $\sigma_{\hat{I}^z}^2 = N/4$.

\begin{figure}[t]
\centering
\includegraphics[scale=0.125]{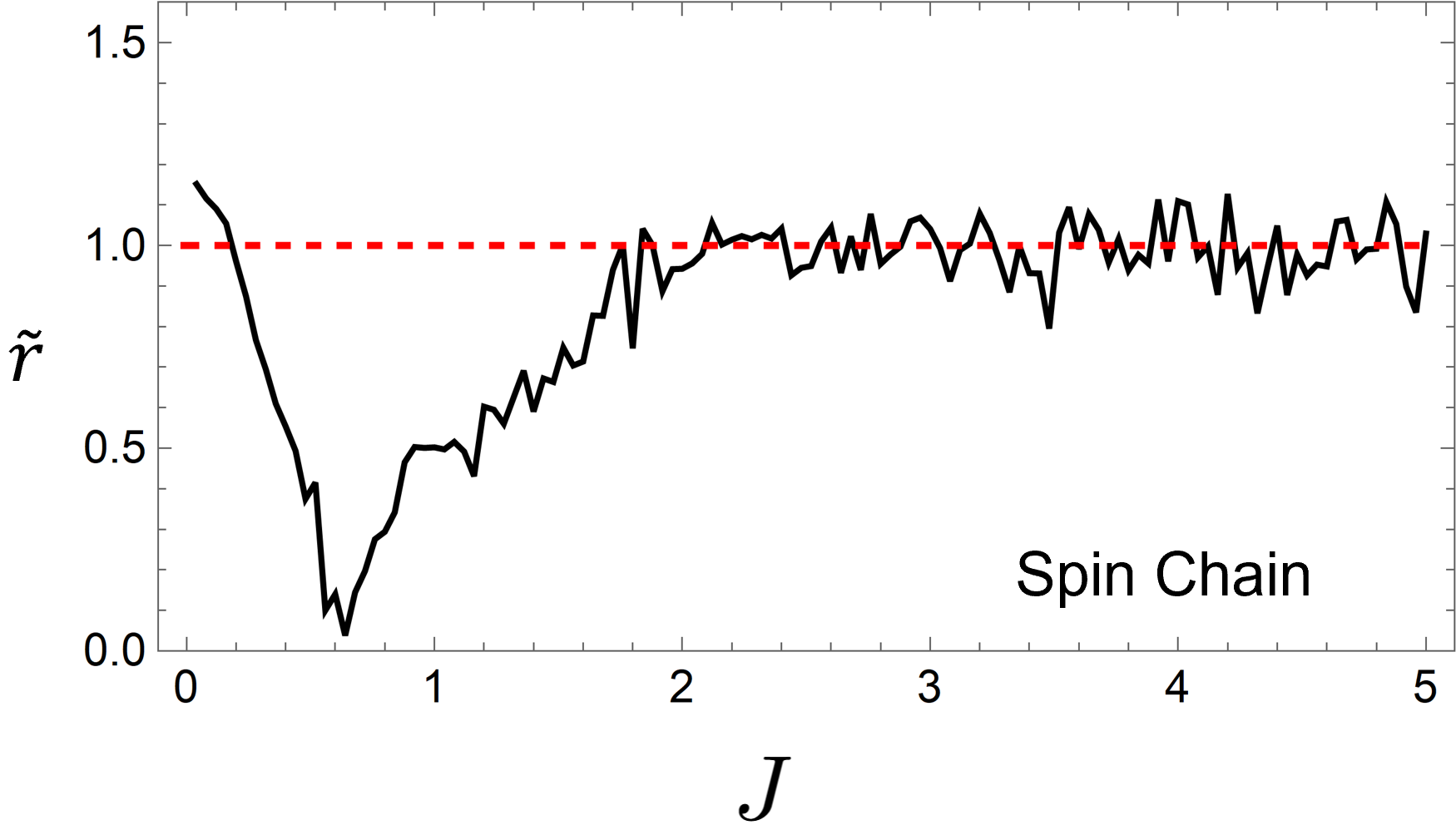}
\caption{Scaled mean level-spacing ratio, $\tilde{r}$,  as a function of the nearest neighbor interaction strength, $J$.  The spacings are calculated from the eigenphases of the Floquet operator in Eq.\ \eqref{eq:floqSC} with $N = 10$, $M = 1.77$ and the set of angles $\{\Theta_i\}$ chosen randomly between zero and $7\pi/32$.}
\label{fig:rscaledSC}
\end{figure}

To test these predictions, we again look at a kicked system to generate the chaotic dynamics.  The particular Hamiltonian we use takes the form of Eq.\ \eqref{eq:kickham} with terms

\begin{eqnarray}
    \hat{H}_{\mathrm{free}} &=& J \sum_i^{N-1} \hat{\bm{s}}_{i+1}\cdot \hat{\bm{s}}_i \label{eq:freekickSC0}\\
    \hat{H}_{\mathrm{kick}} &=& M \sum_i^N \left [ \cos(\Theta_i) \hat{s}_i^x + \sin(\Theta_i) \hat{s}_i^z \right ].
    \label{eq:freekickSC}
\end{eqnarray}
where $\hat{s}_i^\alpha = \hat{\sigma}_i^\alpha/2$ is a spin-1/2 operator at the $i^{\mathrm{th}}$ site and $\hat{\bm{s}}_i = (\hat{s}_i^x,\hat{s}_i^y,\hat{s}_i^z)$.  The parameter $J$ is the nearest neighbor interaction strength and $M$ is the strength of a magnetic field pointing in the spin $xz$-plane. The angles $\{ \Theta_i\}$ are chosen randomly between zero and $7 \pi /32$.  Together, Eqns.\ \eqref{eq:freekickSC0} and \eqref{eq:freekickSC} are a variation of the kicked Ising model \cite{prosen02,prosen04,prosen07} where $\hat{H}_{\mathrm{free}}$ is the isotropic Heisenberg interaction instead of the usual Ising interaction, $\hat{H}_{\mathrm{Ising}}=\sum_i^{N-1} \hat{s}^z_{i+1}\hat{s}^z_i$. We calculate the scaled mean level-spacing ratio of the eigenphases from the Floquet operator

\begin{equation}
\hat{U}_{F} =  e^{-i M \sum_i^N \left [ \cos(\Theta_i) \hat{s}_i^x + \sin(\Theta_i) \hat{s}_i^z \right ]}e^{-i J\sum_i^{N-1} \hat{\bm{s}}_{i+1}\cdot \hat{\bm{s}}_i} 
\label{eq:floqSC}
\end{equation}
and plot them in Fig.\ \ref{fig:rscaledSC}.  It is shown that for the parameter values we use, the system becomes fully chaotic with interaction energies in the range $2\leq J \leq3$, where $\tilde{r}$ begins to oscillate around unity. 

\begin{figure}[t]
\centering
\includegraphics[width=\columnwidth]{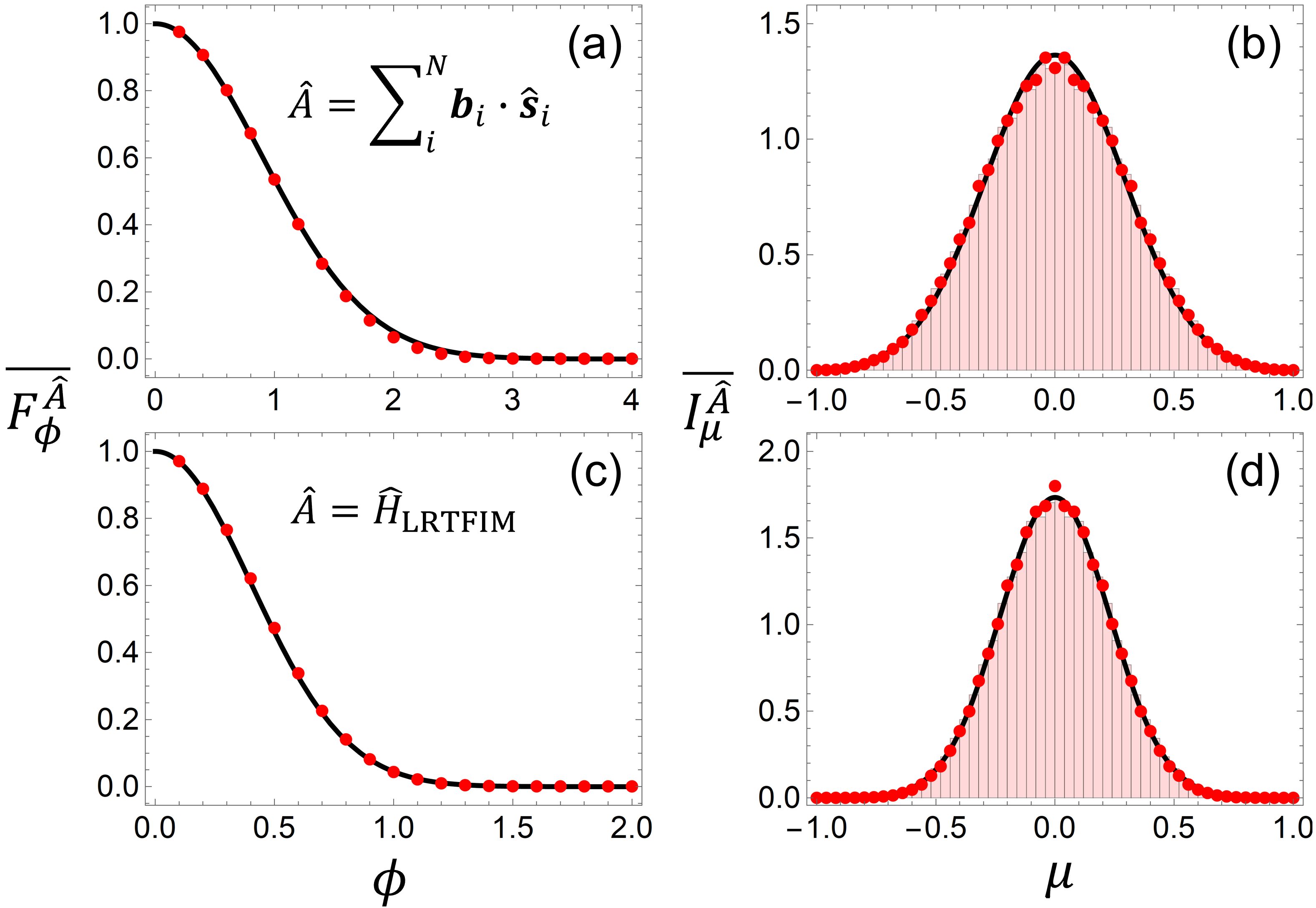}
\caption{FOTOCs and MQCs for spin chains. In all panels, red dots represent numerical results and black curves denote the corresponding analytic expressions. The layout follows that of Fig.\ \ref{fig:FOTOCpic}, with the top row corresponding to the generator $\hat{A} = \sum_i^N \bm{b}_i \cdot\hat{\bm{s}}_i$ and the bottom row to $\hat{A} = \hat{H}_\mathrm{LRTFIM}$, defined in Eq.\ \eqref{eq:LRTFIM}. The analytic FOTOCs in the first column are given by Eq.\ \eqref{eq:FOTOCSC}, while the MQCs in the second column are given by Eq.\ \eqref{eq:MQCSC}.  Top row: the magnetic-field strength at each site drawn randomly from the interval $[0,2]$ and its direction sampled uniformly over the unit sphere in the top row. Bottom row: $b/J_0 = 1$ and $\nu = 2$. All numerical results are calculated with $N = 10$ and the dynamics is averaged over 200 kicks.}
\label{fig:FOTOCpicSC}
\end{figure}

\subsubsection{Spatially Dependent Magnetic Field}

One of the simplest perturbations to consider is a spatially varying magnetic field, which generates a site-dependent rotation of the form $\hat{A} = \sum_i^N \bm{b}_i \cdot \hat{\bm{s}}_i$.  Here, $\bm{b}_i = b_i \bm{n}_i$ denotes the magnetic field applied at site $i$, with magnitude $b_i = \vert \bm{b}_i \vert$ and direction specified by the unit vector $\bm{n}_i$. The variance of the spectrum is

\begin{equation}
    \sigma_A^2 = \frac{1}{4} \sum_i^N b_i^2
    \label{eq:Avar1}
\end{equation}
where the factor of $\tfrac{1}{4}$ comes from the infinite temperature  variance of the spin operator $\hat{\bm{s}}_i$.  Figures \ref{fig:FOTOCpicSC}(a) and (b) compare the numerical (red dots) LTAs of the FOTOC and MQCs with the analytical (black curves) expressions in Eqs.\ \eqref{eq:FOTOCSC} and \eqref{eq:MQCSC}, using Eq.\ \eqref{eq:Avar1} for the variance.  There is excellent agreement between the numerical and analytical results, both exhibiting Gaussian-shaped distributions.  In these calculations, the field strengths $b_i$ are sampled uniformly from $[0,2]$. The corresponding directions, $\bm{n}_i = (\sin\theta_i\cos\phi_i,\sin\theta_i\sin\phi_i,\cos\theta_i)$, are chosen by sampling the polar and azimuthal angles $\theta_i \in \left [0,\pi \right ]$ and $\phi_i \in \left [ -\pi, \pi\right ]$, respectively.


\subsubsection{Long-Range Transverse Field Ising Model}

To analyze a much different operator that is less local, we consider the long-range transverse field Ising model (LRTFIM), $\hat{A} = \hat{H}_\mathrm{LRTFIM}$, which has the form

\begin{equation}
    \hat{H}_\mathrm{LRTFIM} = \sum_{i<j}^N J_{i,j} s_i^{x}s_j^{x} + b \sum_i^N s_i^z.
    \label{eq:LRTFIM}
\end{equation}
Often the long-range coupling has an algebraic decay, $J_{i,j} = \tfrac{J_0}{\vert i-j\vert^\nu}$, which enables the LRTFIM to model dipole-dipole ($\nu = 3$), van der Waals ($\nu = 6$), and nearest-neighbor ($\nu = \infty$) interactions among others.  For $J_0 > 0$ there is a QPT at $b = b_c$ from an antiferromagnetic phase ($b<b_c$) to a paramagnetic phase ($b>b_c$), however, the phase diagram is nontrivial as $b_c$ depends on the value of $\nu$ \cite{koffel12,hauke13,puebla19}.  As per our previous analysis, this information gets washed out and the only thing that matters is the variance of the spectrum which is

\begin{equation}
    \sigma_A^2 = \frac{1}{4} \left (\frac{1}{4}\sum_{i<j}^N J_{i,j}^2 + N b^2 \right).
    \label{eq:Avar2}
\end{equation}
For large $N$, the expression can be further approximated giving $\sigma_A^2 \approx \tfrac{N}{4} \left [\tfrac{1}{4}\zeta(2\nu) J_0^2+ b^2 \right ]$ where $\zeta(x)$ is the zeta function. 

Figures \ref{fig:FOTOCpicSC}(c) and (d) compare the numerical results with the analytic expressions for the LTAs of the FOTOC and MQCs, respectively, for $N = 10$, $b/J_0 = 1$ and $\nu = 2$. Excellent agreement is shown when the variance in Eq.\ \eqref{eq:Avar2} is used in the analytic expressions. Since these quantities are determined entirely by $\sigma_A^2$, however, they cannot distinguish between different phases of the LRTFIM because distinct combinations of $b$, $J_0$ and $\nu$ may yield the same variance resulting in identical FOTOC and MQC distributions. Moreover, comparison of panels (c) and (d) with panels (a) and (b), respectively, demonstrates that infinitely many configurations of the local fields ${\bm{b}_i}$ can produce the same variance as the LRTFIM. Thus, for systems with more local interactions, the LTAs of the FOTOC and MQCs do not contain sufficient information to uniquely identify the underlying perturbing operator.

\section{Conclusion and Discussion}

In this work, we have investigated whether the spectral properties of an unknown perturbing operator can be characterized through the long-time averages of FOTOCs, MQCs, and QFI. We have shown that, under fully chaotic and ergodic dynamics, these quantities become largely independent of the initial state and the Hamiltonian generating the evolution, and are instead determined by the DOS of the perturbing operator. Among the quantities considered, the MQCs provide the clearest signatures of the underlying spectral structure. For fully connected spin systems, we demonstrated that they distinguish between rotation and twisting generators, with the latter exhibiting a pronounced peak associated with spectral clustering. More remarkably, when the perturbing operator exhibits a QPT, the MQCs develop kinks that reveal the presence and location of singularities in the DOS associated with ground-state and excited-state QPTs, as demonstrated using the LMG model.

Our results also show important limitations on the information that can be extracted about an unknown perturbation within our scheme. Since the MQCs depend on spectral differences, they cannot uniquely reconstruct the DOS, while the QFI contains even less information, being determined only by its variance. These limitations become particularly apparent in spin chains with local or quasi-local interactions, where the DOS of otherwise distinct operators tend to approach a Gaussian distribution. This results in their long-time averaged FOTOCs and MQCs becoming nearly indistinguishable, making it difficult to characterize the underlying perturbation. Nevertheless, our findings establish a connection between quantum chaos, metrological quantities, and the spectral properties of unknown operators. Rather than simply obscuring information about a perturbation, chaotic dynamics can provide a universal setting in which its global spectral features become accessible, particularly through MQC measurements. 




\appendix

\section{Long-Time Averages for Mixed Initial States\label{sec:LTAmixed}}

If the initial state in Eq.\ \eqref{eq:FOTOC} is mixed,

\begin{equation}
    \hat{\rho}(0) = \sum_n q_n \vert \psi_n \rangle \langle \psi_n\vert,
\end{equation}
where $\sum_n q_n = 1$, then the LTA of the FOTOC becomes


\begin{widetext}
\begin{equation}
    \overline{F_\phi^{\hat{A}}}^\prime = \sum_{n,n^\prime} \sum_{i,j} q_n q_{n^\prime} e^{i \phi (a_i - a_j)} \overline{ r_{i,n}(k) r_{i,n^\prime}(k) r_{j,n}(k) r_{j,n^\prime}(k) e^{i \left [ \theta_{i,n}(k) - \theta_{i, n^\prime}(k) - \theta_{j,n}(k) + \theta_{j,n^\prime}(k)\right ]}}
    \label{eq:FOTOCM}
\end{equation}
\end{widetext}
%
where $r_{i,n}(k) = \vert\langle a_i \vert \hat{U}_F^k\vert\psi_n\rangle \vert$ and $\theta_{i,n}(k) = \mathrm{arg} \left [ \langle a_i \vert \hat{U}_F^k\vert\psi_n\rangle\right ]$.  As in the pure state case, we assume that sufficiently chaotic dynamics result in the amplitudes and phases effectively uncorrelated at long times. Under this assumption, the LTA of Eq.~\eqref{eq:FOTOCM} factorizes into the product of LTAs of its constituent factors, allowing the amplitude and phase contributions to be treated independently.  Assuming ergodicity, the LTA of the amplitudes is approximately

\begin{equation}
\overline{ r_{i,n}(k) r_{i,n^\prime}(k) r_{j,n}(k) r_{j,n^\prime}(k)} \approx \frac{1}{\mathcal{D}^2}.
\end{equation}
The phase factor, on the other hand, undergoes rapid fluctuations under chaotic evolution, resulting in its LTA approximately vanishing unless the phases cancel. Such cancellations occur when $n=n'$ or $i=j$. As in Sec.\ \ref{sec:FOTOC}, we ignore the diagonal contributions $(i=j)$ in the regime where the off-diagonal contributions dominate. We therefore make the approximation

\begin{equation}
\overline{e^{i \left [ \theta_{i,n}(k) - \theta_{i, n^\prime}(k) - \theta_{j,n}(k) + \theta_{j,n^\prime}(k)\right ]}} \approx \delta_{n,n^\prime}.
\end{equation}
Combining these results, the LTA of the FOTOC under chaotic dynamics becomes

\begin{eqnarray}
    \overline{F_{\phi,\mathrm{C}}^{\hat{A}}}^\prime &\approx&\sum_{n} q_n^2\frac{1}{\mathcal{D}^2} \sum_{i,j} e^{i \phi (a_i - a_j)} \nonumber \\
    &=& \gamma_0 \overline{F_{\phi,\mathrm{C}}^{\hat{A}}}
    \label{eq:FOTOCCM}
\end{eqnarray}
where, compared to the pure state result, the LTA is simply reduced by a factor equal to the initial state purity. Since the purity enters only as an overall multiplicative factor, the same scaling carries over directly to the LTA of the MQCs, leading to the relations given in Eq.~\eqref{eq:puremixed} of the main text.

\begin{figure}[t]
\centering
\includegraphics[width=\columnwidth]{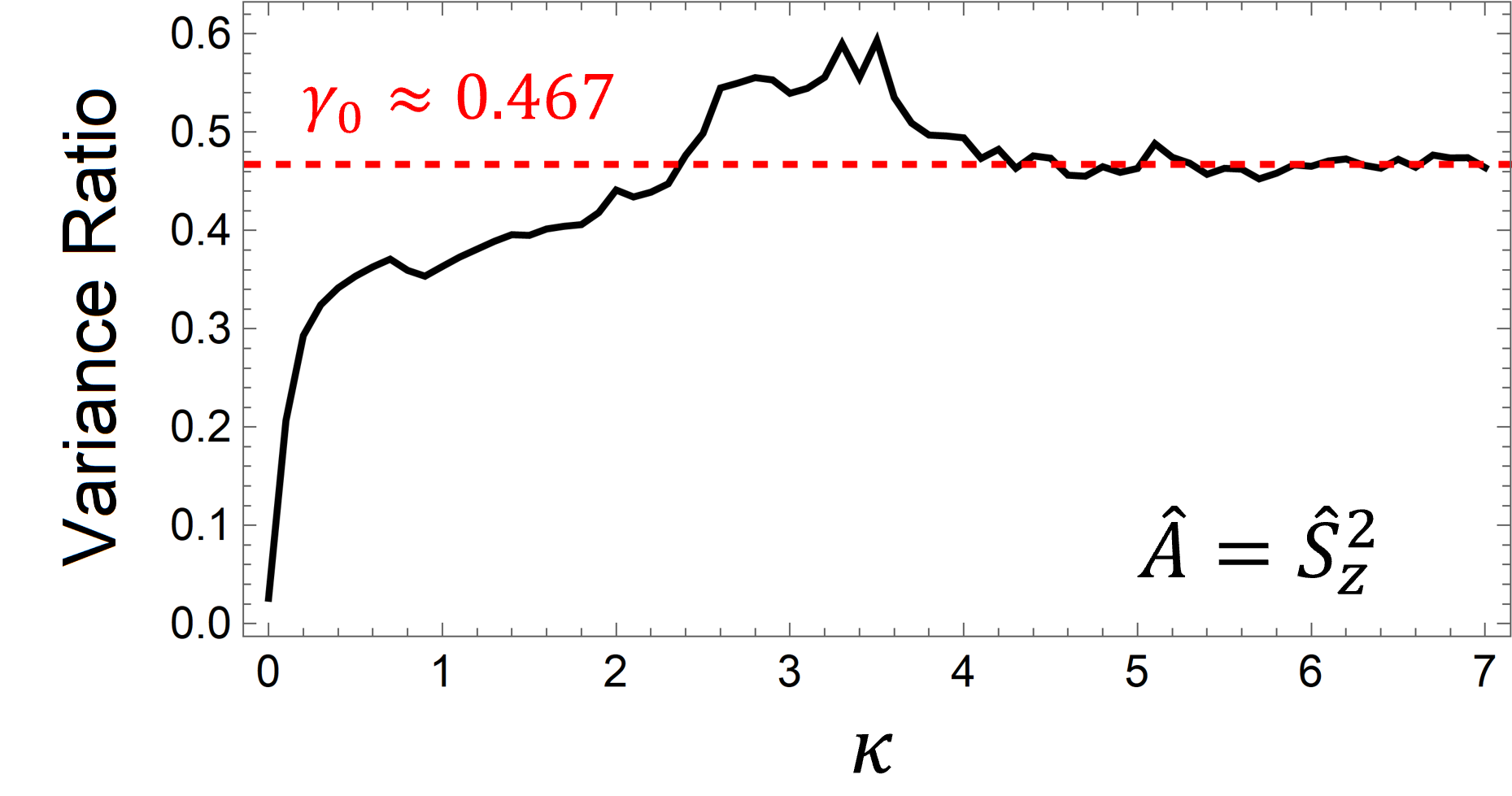}
\caption{Ratio between the mixed initial state LTA of twice the MQC variance  and the pure initial state prediction given in Eq.\ \eqref{eq:OATQFI} as a function of the strength of the all-to-all interactions $\kappa$.  The perturbation is taken to be the OAT operator $\hat{A} = \hat{S}_z^2$.  The red dashed line represents the purity of the initial mixed state given in Eq.\ \eqref{eq:initMC} and is the analytic prediction of the ratio.  The data is generated for $N = 100$ and the LTA is taken over 2000 kicks.}
\label{fig:FOTOCM}
\end{figure}

To illustrate the relation in Eq.\ \eqref{eq:FOTOCCM}, we consider the fully connected spin model with the OAT perturbation, $\hat{A}=\hat{S}_z^2$ and dynamics generated by the Floquet operator in Eq.\ \eqref{eq:floqFC}. As the initial mixed state, we take a thermal state of the LMG Hamiltonian,

\begin{equation}
\hat{\rho}(0)=\frac{1}{Z}e^{-\beta \hat{H}_{\mathrm{LMG}}},
\label{eq:initMC}
\end{equation}
where $Z=\mathrm{tr}\left(e^{-\beta \hat{H}_{\mathrm{LMG}}}\right)$ is the partition function. Figure \ref{fig:FOTOCM} shows the ratio between the LTA of twice the variance of the MQCs given in Eq.\ \eqref{eq:QFI} and its pure initial state prediction given by Eq.\ \eqref{eq:OATQFI} as a function of $\kappa$. The data were generated using $\Lambda=2$, $\beta=1$, and $N=100$, corresponding to an initial state purity of $\gamma_0 \approx 0.467$. As shown in the figure, the ratio approaches $\gamma_0$ and exhibits only small fluctuations for $\kappa \gtrsim 4.4$. This is consistent with the results in Fig.\ \ref{fig:rscaledGS}, which indicate the onset of fully chaotic dynamics at approximately the same value of $\kappa$.

\bibliography{bib_MQC} \label{References}

\end{document}